\documentclass[conference,a4paper]{IEEEtran}

\usepackage{cite}
\usepackage{amsmath,amssymb,amsfonts}
\usepackage{graphicx}
\usepackage{booktabs}
\usepackage{multirow}
\usepackage{url}
\usepackage{xurl}
\usepackage{textcomp}
\usepackage{xcolor}
\usepackage{array}
\usepackage{balance}
\usepackage{hyperref}

\graphicspath{{figures/}}

\title{User-Intent Alignment in Text-to-SQL: Comparing Business-Intent and SQL-Realisation Clarification}

\author{\IEEEauthorblockN{Heeyong Eun}
\IEEEauthorblockA{\textit{Department of Computer Science} \\
\textit{University of York}\\
York, United Kingdom}}

\begin{document}
\maketitle

\begin{abstract}
Text-to-SQL systems can generate executable SQL while returning information that differs from the user's intended request. This study compares business-intent clarification before database grounding and SQL-realisation clarification during grounding, examining their behaviour, correctness, strengths and limitations when applied individually and in combination. BIF-only, SIF-only, and BIF-SIF are evaluated on the same 1,534 BIRD development queries using GPT-5-mini in a zero-shot setting. A simulated user refers to the question, evidence, and benchmark gold SQL when answering clarification questions; gold SQL is not supplied directly to the final SQL generator. RQ1 analyses 807 retained clarification questions: BIF-only most frequently addresses term or target interpretation and result selection, whereas SIF-only most frequently addresses table relationships, joins, returned identifiers, and output forms. RQ2 finds Official BIRD EX of 59.71\% for BIF-only, 56.13\% for SIF-only, and 65.71\% for BIF-SIF, with significant paired differences. RQ3 examines all 486 differing outcomes, including 279 direct BIF-only/SIF-only disagreements. BIF-SIF succeeds on 150 queries that both single-responsibility architectures fail, while 57 show the reverse pattern. Among 168 executable regressions, output representation distortion, over-projection, predicate or scope distortion, and source or join distortion account for 79.76\% of primary observed failure mechanisms. Direct clarification--SQL linkage occurs at similar rates in correct and incorrect differing-outcome cases (71.52\% and 71.18\%), showing that a clarified choice appearing in SQL does not guarantee correctness. Together, the results show distinguishable clarification patterns and significantly higher aggregate correctness for the implemented BIF-SIF architecture, alongside complementary coverage and query-level regressions under oracle-assisted interaction. The source code, execution logs, and analysis scripts
are publicly available on GitHub\footnotemark.
\end{abstract}

\footnotetext{%
\url{https://github.com/HeeyongEun1982/UIAinText2SQL}}


\section{Introduction}

Natural-language interfaces to databases aim to translate a user's information need into executable SQL without requiring the user to understand the underlying schema. In realistic settings, however, users express requests in business terms rather than in tables, columns, joins, or aggregation operators. Expressions such as ``best-performing customers'', ``usable accounts'', or ``recent transactions'' can be meaningful to a user while still leaving several decisions open. A Text-to-SQL system can therefore generate syntactically valid SQL and still return a result that does not match the intended request.

The BIRD benchmark reflects part of this challenge by combining natural-language questions with realistic relational databases, actual values, and external evidence needed to interpret domain-specific requests \cite{bird2023}. Yet even when evidence is available, unresolved decisions can arise at different levels. One request may leave open what a business term means, which population or calculation is intended, or which result should be selected. Another may be sufficiently clear at that level but still admit several ways to realise the requirement through tables, relationships, identifiers, aggregation grain, or output structure.

Interactive Text-to-SQL research has shown that clarification can improve correctness by asking users to resolve uncertainty rather than forcing the system to commit silently to one interpretation \cite{yao2019model,li2020piia,sphinteract2025,ding2025ambisql}. The aim of this study is to compare business-intent clarification and SQL-realisation clarification when applied individually and in combination, examining their clarification behaviour, final correctness, respective strengths and limitations, and the effects observed when they are combined. The study compares three clarification architectures rather than re-evaluating clarification against a no-interaction baseline.

Two responsibilities are distinguished. \emph{Business-intent clarification} concerns what information the user wants: the intended term or target, calculation meaning, target or temporal scope, result-selection rule, and requested result. \emph{SQL-realisation clarification} concerns how that requirement should be represented in the available database: which tables and relationships should be used, which columns or stored values implement the requirement, what aggregation or result grain is appropriate, and which identifier or output form should be returned. These responsibilities are operationalised in executable architectures and compared through clarification decisions, matched correctness outcomes, and query-level success and failure patterns.

Three architectures are compared on the complete BIRD development set. BIF-only uses a Business Intent Frame (BIF) to clarify business meaning before database grounding, without a separate SQL Intent Frame. SIF-only uses a SQL Intent Frame (SIF) to clarify SQL-realisation decisions during grounding, without separate BIF clarification. BIF-SIF first establishes business intent through BIF and passes the confirmed intent to SIF for grounding and SQL-realisation clarification. Final SQL generation uses both confirmed representations.

The study addresses three research questions:
\begin{description}
    \item[\textbf{RQ1.}] \emph{How do BIF-only and SIF-only architectures differ in the types and patterns of clarification decisions they handle?}
    \item[\textbf{RQ2.}] \emph{How does Text-to-SQL correctness differ among BIF-only, SIF-only, and BIF-SIF architectures on the same BIRD queries?}
    \item[\textbf{RQ3.}] \emph{What query-level success, failure, and regression patterns distinguish BIF-only, SIF-only, and BIF-SIF architectures, and what do they reveal about their relative strengths and limitations?}
\end{description}

The three research questions address complementary aspects of the research aim. RQ1 characterises the types and patterns of decisions selected for clarification by BIF-only and SIF-only. RQ2 compares end-to-end correctness across the three architectures on matched queries. RQ3 examines query-level successes, failures, and regressions to describe where the architectures differ and what changes are observed under BIF-SIF. Together, they assess the strengths and limitations of the individual approaches and the effects of retaining both responsibilities.

The contributions are threefold. First, the study implements executable BIF-only, SIF-only, and BIF-SIF architectures that enable comparison on the same 1,534-query population. Second, it characterises the clarification decisions handled by the two single-responsibility architectures and compares the final correctness of all three architectures using paired statistical analysis. Third, it provides a query-level census of all 486 differing outcomes, including additional successes and regressions under BIF-SIF, SQL-component differences, and correspondence between clarification records and final SQL. These contributions jointly support the comparison of the two clarification approaches individually and in combination.

\section{Related Work}

\subsection{Interactive Clarification in Text-to-SQL}

Interactive semantic parsing predates current large language models. MISP models interaction around uncertain decisions in the current semantic parse and asks for user feedback when intervention is required \cite{yao2019model}. PIIA instead presents natural-language multiple-choice clarification questions, allowing users to resolve uncertainty without editing SQL directly \cite{li2020piia}. These systems established that clarification can be attached to specific decisions rather than treated as a single judgement about the entire query.

LLM-based systems extend this idea. Sphinteract uses a Summarize--Review--Ask procedure to identify ambiguity, formulate targeted clarification questions, and incorporate feedback into subsequent SQL generation \cite{sphinteract2025}. Its automated BIRD evaluation uses a Feedback Oracle that receives the clarification question and benchmark gold SQL to generate a response, providing a precedent for simulated clarification when live users are unavailable. AmbiSQL detects several sources of ambiguity---including schema elements, stored values, intended SQL operations, external context, and temporal or spatial references---and converts them into targeted multiple-choice questions \cite{ding2025ambisql}.

Recent benchmarks increasingly treat ambiguity and interaction as first-class evaluation problems. PRACTIQ includes ambiguous and unanswerable conversational queries \cite{practiq2025}, while CLARITY evaluates both ambiguity detection and localisation of the underlying source \cite{clarity2026}. BIRD-INTERACT introduces a dynamic environment in which an agent can request clarification, explore databases and knowledge sources, and act on execution results \cite{bird_interact2026}. Particularly relevant to this study, BIRD-INTERACT distinguishes intent-level and implementation-level ambiguity, showing that high-level meaning and detailed SQL decisions can remain uncertain at different points. Its taxonomy, however, is not identical to the BIF/SIF boundary used here, and its goal is broader benchmark construction rather than a controlled architecture comparison of the two clarification responsibilities.

\subsection{Ambiguity, Underspecification, and Decision Boundaries}

A useful distinction for this study is between ambiguity and underspecification. Ambiguity arises when a phrase permits multiple plausible interpretations; for example, ``top customers'' may leave open whether ranking is by transaction value, transaction count, or another business measure. Underspecification arises when a decision required for SQL is simply absent, such as the date boundary implied by ``recent'', the treatment of ties, or the identifier to be returned. In both cases a model can still produce executable SQL by choosing a plausible assumption, so executability is not evidence that the unresolved decision has been aligned with the user's intended result.

This distinction matters because an unresolved decision can occur before or after database grounding. A business-level decision may determine the population, metric, temporal meaning, or selection rule that the user intends. Once those choices are fixed, the database can still offer more than one realisation: multiple join paths may connect the relevant entities, several columns may encode similar concepts, an aggregate may be computed at different grains, or the system may return an internal identifier rather than the requested business-facing value. The same surface phrase can therefore participate in different decision problems depending on what information is already fixed.

BIF and SIF define operational responsibility boundaries in the implemented systems rather than a universal taxonomy of uncertainty. The comparison examines what decisions each single-responsibility architecture selects for clarification, how correctness differs across the three architectures, and which query-level successes and failures accompany those differences. Similar concepts may occur at both levels, so clarification behaviour and final outcomes are considered together when assessing the implemented approaches.

\subsection{Grounding and SQL-Realisation Decisions}

Understanding a request does not automatically determine how it should be represented in a database. Schema-linking work has repeatedly shown that connecting natural-language expressions to the correct tables and columns is central to Text-to-SQL performance \cite{schema_linking_reexamined2020,rethinking_schema_linking2026}. The problem becomes harder as schemas grow and similar candidates compete for selection; recall-oriented methods therefore seek to avoid losing required schema elements early in the pipeline \cite{divide_link_conquer2025}.

Grounding also includes relational and operational decisions. Multi-table queries require a valid join path, and recent analyses show that join-hop depth can become a major failure source \cite{schemascope2026}. Result grain, duplicate handling, aggregation, sorting, ranking, NULL handling, and output projection can also change execution results even when the broad user intent appears clear \cite{bird_interact2026,ding2025ambisql}. These decisions motivate treating SQL realisation as a clarification responsibility in its own right rather than assuming that a resolved natural-language interpretation uniquely specifies the final query.

\subsection{Separating Interpretation from Formal Realisation}

Prior semantic-parsing work has also separated interpretation from formal parsing: Disambiguate First, Parse Later generates natural-language interpretations before formal parsing, while Fine-grained Query Understanding constructs semantic information before connecting entities to schema and values \cite{disambiguate_first2025,finegrained_query_understanding2022}. Together with BIRD-INTERACT's intent-level versus implementation-level distinction, these studies motivate separating interpretation from realisation. The gap addressed here is a direct empirical comparison of business-intent and SQL-realisation clarification applied individually and in combination on the same query population, covering clarification behaviour, final correctness, and query-level strengths and limitations.

\section{Methodology and Architecture}

\subsection{Research Design}

The same 1,534 BIRD development queries are processed by BIF-only, SIF-only, and BIF-SIF. Each query therefore produces three matched outcomes rather than independent samples. RQ1 uses individual clarification turns as its unit of analysis. RQ2 and RQ3 use the query as the unit of analysis and compare the three architecture outcomes for the same identifier. This paired design supports both aggregate comparison and direct analysis of which queries change from correct to incorrect or vice versa.

The three conditions share BIRD questions, evidence, SQLite databases, schema information, GPT-5-mini, execution environment, and correctness evaluator. They differ in which clarification responsibility is retained and in the intermediate representation supplied to SQL generation. BIF-only retains business-intent clarification, SIF-only retains SQL-realisation clarification, and BIF-SIF retains both responsibilities.

\begin{figure*}[t]
    \centering
    \includegraphics[width=0.98\textwidth]{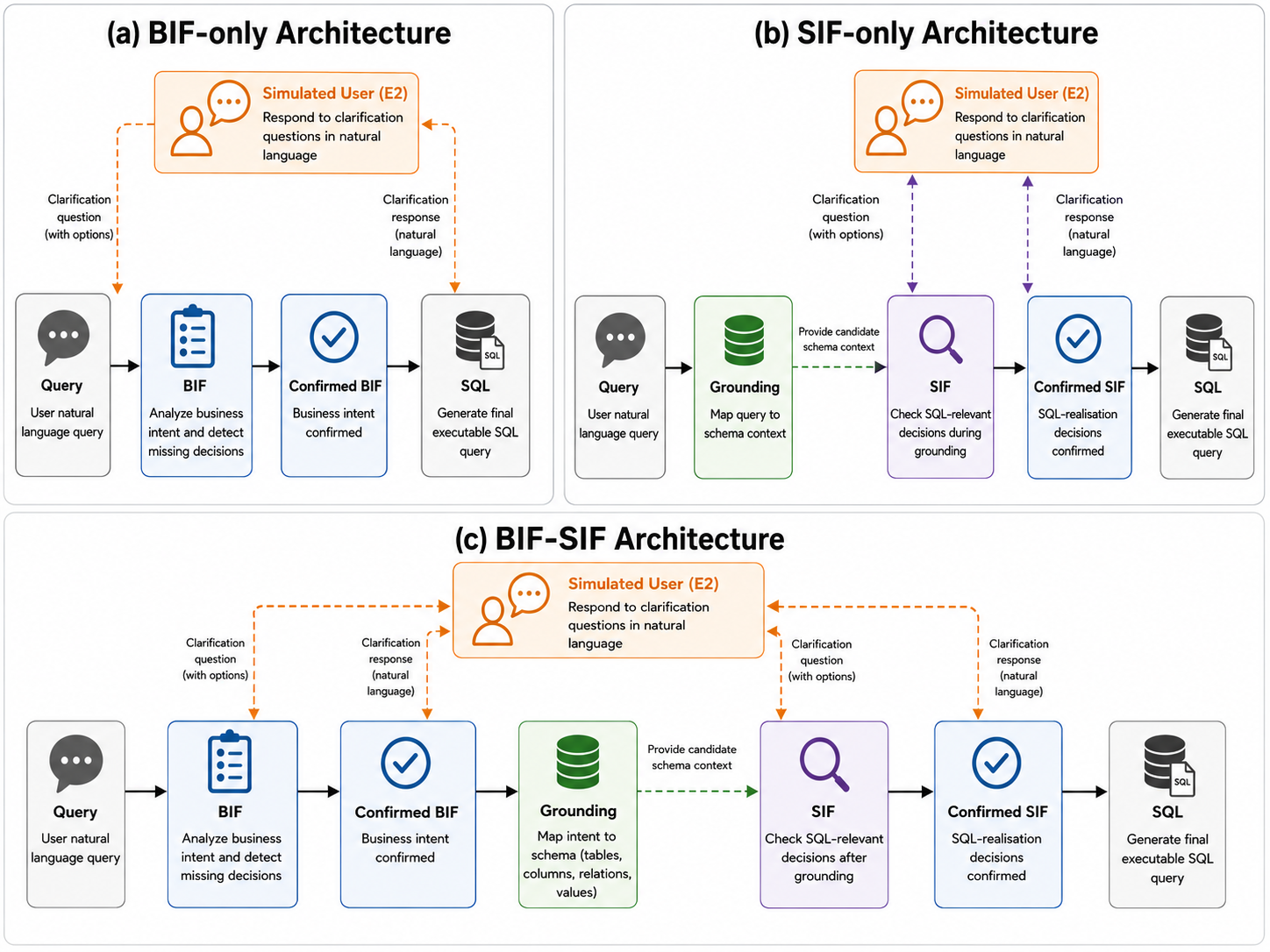}
    \caption{Implemented BIF-only, SIF-only, and BIF-SIF architectures. BIF clarifies business intent before database grounding; SIF clarifies SQL-realisation decisions during grounding. In BIF-SIF, confirmed business intent is passed to SIF, and both confirmed representations inform final SQL generation.}
    \label{fig:architecture}
\end{figure*}

Figure~\ref{fig:architecture} shows the execution paths of the three implemented architectures. BIF-only confirms business intent before final SQL generation with schema context. SIF-only constructs and clarifies a schema-grounded plan directly from the question and evidence. BIF-SIF passes the business intent confirmed by BIF to SIF, and final SQL generation receives both confirmed business intent and confirmed SIF. The common inputs, execution policy, and evaluation procedure support matched comparison, while intermediate representations and architecture-specific prompts differ.

The architectural comparison in Figure~\ref{fig:architecture} establishes the experimental basis for the three research questions: RQ1 compares the decisions clarified by the two single-responsibility systems, RQ2 compares their correctness on the same query population, and RQ3 examines the query-level gains and regressions that appear when the responsibilities are retained together.

\subsection{Operationalising the Clarification Responsibilities}

The responsibility boundary is operational rather than purely terminological. BIF resolves choices that can change the requested information before committing to a database implementation: domain-term or target interpretation, calculation meaning, entity or temporal scope, result selection, and other choices about what should be returned. It is constrained away from physical implementation questions such as which tables or columns should be used. A user can therefore answer a question such as whether ``highest'' means one result or all ties without needing schema knowledge.

SIF focuses on decisions that arise when an understood requirement is grounded into a particular database: competing table relationships or join routes, mappings from business concepts to stored values, aggregation grain, grouping and duplicate handling, ordering, and returned identifier or output representation. Its questions remain non-technical for the user, but the alternatives correspond to concrete realisation choices capable of changing the executable result.

The RQ1 classification uses the decision criteria defined for this study. BIF categories are term or target interpretation, result selection, calculation method, target scope, condition application, temporal scope, calculation unit, and output content. SIF categories are request not directly represented in the schema, table relationship or join, temporal column or record version, metric and aggregation, schema application of target and filter, sorting and result selection, literal/code/unit, output column or identifier, and competing table or column. Similar concepts can occur at both levels: BIF may ask which calculation the request means, while SIF asks how an understood calculation should be realised using stored data.

\subsection{BIF-only}

BIF-only begins by organising business intent from the natural-language question and BIRD evidence. Separately extracted schema context is not provided to the intent analyser, although BIRD evidence may itself contain column names, formulas, or value mappings. The analyser identifies the purpose of the question, target of analysis, requested outputs, explicit conditions, and items that require clarification. Candidate clarification targets include whether ``highest'' means one result or all ties, which population forms the denominator of a ratio, or which date should define a period. It is explicitly constrained away from physical implementation questions such as which tables should be joined or which columns should be selected.

When clarification is required, a question-generation component expresses the issue as a natural-language question with candidate options and the simulated user responds. Up to seven clarification questions from the initial issue list may be processed. The responses accumulate as constraints rather than replacing the original request. The final intermediate representation is a natural-language \emph{confirmed business intent} containing the goal, target, output, conditions, and clarification responses. BIF-only then generates SQL using the original question, evidence, confirmed business intent, and complete schema context; it does not construct a separate SIF.

\subsection{SIF-only}

SIF-only omits separate business-intent clarification and connects the original question directly to the database structure. An initial SIF is constructed from the question, evidence, table names, column names, and data types. The SIF is a structured realisation plan covering required tables, relationships, output columns or calculations, filtering, grouping, ordering, and row limits.

When multiple schema elements or relationships could realise the same understood requirement, the issue is recorded as a \emph{schema conflict}. This differs from a BIF issue: the requirement itself may be understood, but the database offers competing implementations. Up to two conflicts from the initial list are converted into non-technical clarification questions. The confirmed SIF retains the initial plan and augments it with the clarification question, options, selected option, natural-language response, analysis, and technical rationale. Final generation uses this representation together with richer schema context that includes table definitions, descriptions, relationships, and candidate stored values.

\subsection{BIF-SIF}

BIF-SIF retains both responsibilities. Its BIF component is the same as in BIF-only, but passes confirmed business intent to SIF. The grounded SIF draft represents 13 technical contracts covering objective, population, scope, predicates, deferred grounding, selections and joins, expressions, time constraints, aggregations, groupings, comparisons, outputs, and traceability. Four business-readable inspection areas form the user-facing confirmation layer over these contracts: (1) target entities and relationships, (2) calculation and metric, (3) result grain and duplication, and (4) returned result.

The prompt specifies all four inspection perspectives for every query, rather than generating questions only after selectively detecting a problem. Questions are generated for one common SIF draft; responses are collected and incorporated into the confirmed SIF without regenerating questions based on earlier answers. E2 may provide a free-form response when the options do not adequately express the intended meaning. The implementation has no additional validator enforcing exactly one unique question per perspective; the four areas describe the prescribed coverage rather than a separately verified question count.

The final BIF-SIF SQL generator receives the original question, BIRD evidence, complete schema context, confirmed business intent, and confirmed SIF. Importantly, the SIF implementation in BIF-SIF is not identical to the independently implemented SIF-only system. SIF-only constructs an initial plan directly from the question and compact schema information and augments it with conflict records. BIF-SIF constructs its SIF draft from the confirmed business intent and incorporates the four clarification perspectives. Consequently, BIF-SIF is evaluated as a complete architecture rather than as a mechanical concatenation of the two single-responsibility implementations.

\subsection{SQL Generation, Execution, and Traceability}

Each architecture uses an architecture-specific SQL-generation prompt but follows the same execution policy. Generated text is normalised to one SQL statement, non-read-only statements are blocked, and the SQLite database is opened in read-only mode. A preflight execution detects syntax, missing-schema, and timeout failures. A correction component may be invoked once after preflight failure, using the original question, evidence, failed SQL, and execution error. It does not receive a correctness comparison against the gold SQL and does not restart BIF or SIF clarification.

Execution artifacts are preserved by query identifier. Logs link model requests and responses, clarification questions and answers, confirmed intermediate representations, candidate and final SQL, execution status, and per-query BIRD EX. Gold-SQL-bearing simulated-user calls are stored separately from general generation requests, enabling inspection of which components directly received the gold SQL. This traceability supports the RQ3 analysis of whether a clarification choice was already visible before final SQL generation.

\section{Experimental Setup}

\subsection{Dataset and Common Conditions}

The experiment uses the complete BIRD development set: 1,534 natural-language queries distributed across 11 SQLite databases \cite{bird2023}. No sampling or query selection is applied. The same question, evidence, database, schema, and benchmark gold SQL are associated with each query identifier in all three architectures. BIRD evidence is a normal benchmark input and may specify calculation rules or domain-value interpretations. The evaluation is zero-shot: static question--SQL demonstration pairs are not inserted into target-query prompts. Gold Intent Groups and Intent Challenge Sets retained by the project are design and documentation assets, not runtime few-shot examples.

All three architectures use GPT-5-mini and the same environment for SQL execution and evaluation. Processing completed for all 1,534 BIF-only and BIF-SIF queries; one SIF-only query recorded a failed processing status. Final executable SQL was available for 1,529 BIF-only queries, 1,530 SIF-only queries, and 1,530 BIF-SIF queries. Missing SQL, execution errors, and timeouts remain in the denominator and are scored as incorrect.

All reported scores are obtained by re-evaluating the preserved final SQL from the three architectures with one common local evaluator implementing the official BIRD comparison rules. SQL is neither regenerated nor manually modified during this re-evaluation. Earlier archived BIF-SIF judgements recorded 618 correct queries, compared with 1,008 under the common re-evaluation. The execution commands and error records needed to reproduce the archived evaluation were not preserved, so only the common re-evaluation is used for the architecture comparison and subsequent analyses.

The complete query population supports both the aggregate comparison and a census of every differing outcome. Failed, missing, and timed-out outputs remain in the evaluation denominator; exclusions from follow-up SQL-content analyses are reported separately.

\subsection{Simulated User E2}

BIRD does not include a live user who can respond to system-generated clarification questions. The experiment therefore uses a simulated user, E2. E2 receives the original question, BIRD evidence, the clarification question and candidate options, and the BIRD gold SQL. Gold SQL is used as an oracle reference for the benchmark-defined target, analogous to the Feedback Oracle used in Sphinteract's automated evaluation \cite{sphinteract2025}. It is not provided directly to the final SQL generator in any architecture.

E2 responses are incorporated into each architecture's confirmed representation. In SIF-only, the confirmed SIF also retains analysis and technical rationale produced with reference to gold SQL, which the final generator reads alongside the initial plan. Thus, although gold SQL is not a direct generator input, oracle-derived information is passed through the clarification records. The response-generation and incorporation mechanisms follow the architecture-specific procedures described above.

\subsection{Evaluation and Statistical Analysis}

The primary correctness measure is Official BIRD Execution Accuracy (EX). The common evaluator executes preserved predicted SQL and gold SQL against the same database using read-only connections and a 30-second execution timeout. Correctness is determined by set equality of returned rows under the official comparison rules \cite{bird2023}: row order and repeated occurrences of identical rows are ignored, while column order within each row is preserved. Additional or missing distinct rows, a different number or order of columns, execution errors, timeouts, and absent valid final SQL are scored as incorrect.

For RQ1, the analysis considers clarification questions actually presented to E2. Classification is based on the original question, evidence, clarification question, and options. Gold SQL, the option selected by E2, generated SQL, and correctness outcome are excluded from category assignment. Each turn is assigned one decision type according to the choice that varies across its options. BIF-only produced 432 clarification questions across 212 queries. After excluding four SIF-only questions identified during log inspection as potentially originating from test-process records, SIF-only contributed 375 questions across 334 queries. Initial rule-based classifications were reviewed for all 807 retained questions and their options with language-model assistance, revising 127 BIF-only and 120 SIF-only assignments. Each retained question appears exactly once in the final distribution.

For RQ2, each architecture's number of correct queries, EX, and 95\% Wilson score confidence interval are reported \cite{wilson1927}. Because the three binary outcomes are matched by query, overall differences are tested using Cochran's $Q$ \cite{cochran1950}. Pairwise differences use two-sided exact McNemar tests \cite{mcnemar1947}; Holm correction controls the family-wise error rate across the three pairwise comparisons \cite{holm1979}.

For RQ3, each query is represented by the tuple $(B,S,C)$ for BIF-only, SIF-only, and BIF-SIF correctness, producing eight possible outcome patterns. All 486 queries with differing outcomes are examined rather than sampled. Their SQL is compared across six dimensions: output columns and format; filters and values; tables and joins; grouping and duplicate handling; calculation and aggregation; and ordering and number of returned rows. Clarification records are then linked to the final BIF-SIF SQL and classified as direct linkage, partial linkage, conflict, or no related clarification.

\section{Results}

\subsection{RQ1: Clarification Decisions}

RQ1 examines clarification questions that were actually presented to the simulated user. BIF-only generated 432 retained questions across 212 queries. SIF-only contributed 375 retained questions across 334 queries after four test-process records were excluded. Every one of the 807 retained questions was assigned exactly one decision category according to the choice that varied across its options; the classification did not use gold SQL, the selected answer, generated SQL, or correctness outcome.

\begin{figure*}[t]
\centering
\includegraphics[width=0.96\textwidth]{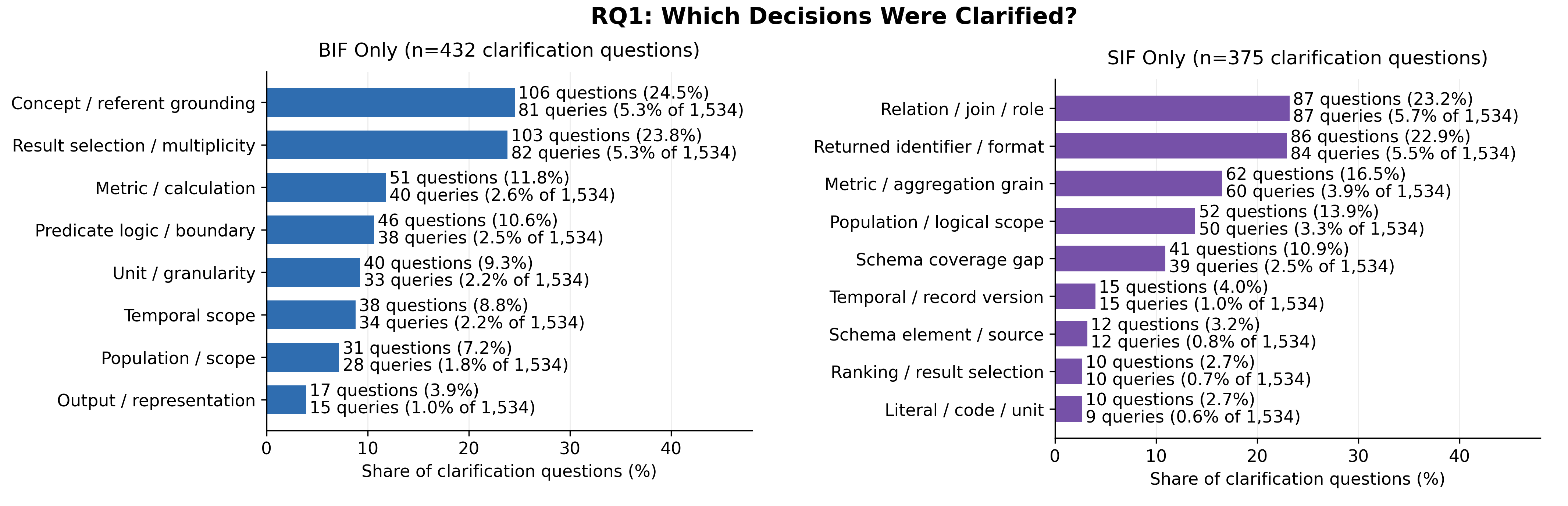}
\caption{RQ1: Distribution of clarification decisions presented in BIF-only and SIF-only.}
\label{fig:rq1}
\end{figure*}

Figure~\ref{fig:rq1} reports the complete decision distribution for both architectures, including question counts, proportions, and query coverage. The difference is visible across the full distributions rather than only in one isolated category. In BIF-only, the two most frequent categories were term or target interpretation, with 106 questions (24.54\%, 81 queries), and result selection, with 103 (23.84\%, 82 queries); together they accounted for 48.38\% of all BIF-only clarification questions. In SIF-only, the two most frequent categories were table relationships or joins, with 87 questions (23.20\%, 87 queries), and returned identifier or output form, with 86 (22.93\%, 84 queries); together they accounted for 46.13\% of SIF-only clarification questions. Calculation-related questions occurred in both architectures, but BIF more often concerned the intended metric or calculation rule, whereas SIF more often concerned how that metric should be realised through database columns and aggregation grain.

The RQ1 result is therefore not simply that the architectures ask different numbers of questions. BIF clarification is concentrated more strongly on deciding what the requested result means and which result should be selected, whereas SIF clarification is concentrated more strongly on how that request should be connected to database structures and represented in the final SQL. Among queries in which BIF clarification occurred, term or target interpretation appeared in 38.21\% and result selection in 38.68\% of clarified queries. For SIF-only, table relationships or joins appeared in 26.05\% and returned identifier or output form in 25.15\% of clarified queries. The distributions therefore show both concentration and breadth: each architecture has characteristic dominant decisions, but neither reduces to a single category.

Calculation-related questions are particularly informative because they occur on both sides of the boundary. A BIF calculation question concerns what calculation is intended---for example, the business definition of a metric or which population should form its denominator. A SIF calculation question concerns how an already understood metric should be realised using available columns, grouping, aggregation, or stored values. The category overlap therefore does not collapse the distinction; it demonstrates that superficially similar concepts can require clarification at different levels of decision making.

RQ1 shows distinguishable clarification patterns consistent with the intended roles of the two architectures: BIF-only concentrates on business meaning and result selection, while SIF-only concentrates on database relationships and output realisation. Calculation-related questions at both levels show that the distinction concerns the decision being resolved, not simply the topic mentioned.

\subsection{RQ2: Official BIRD EX}

\begin{figure*}[t]
\centering
\includegraphics[width=0.92\textwidth]{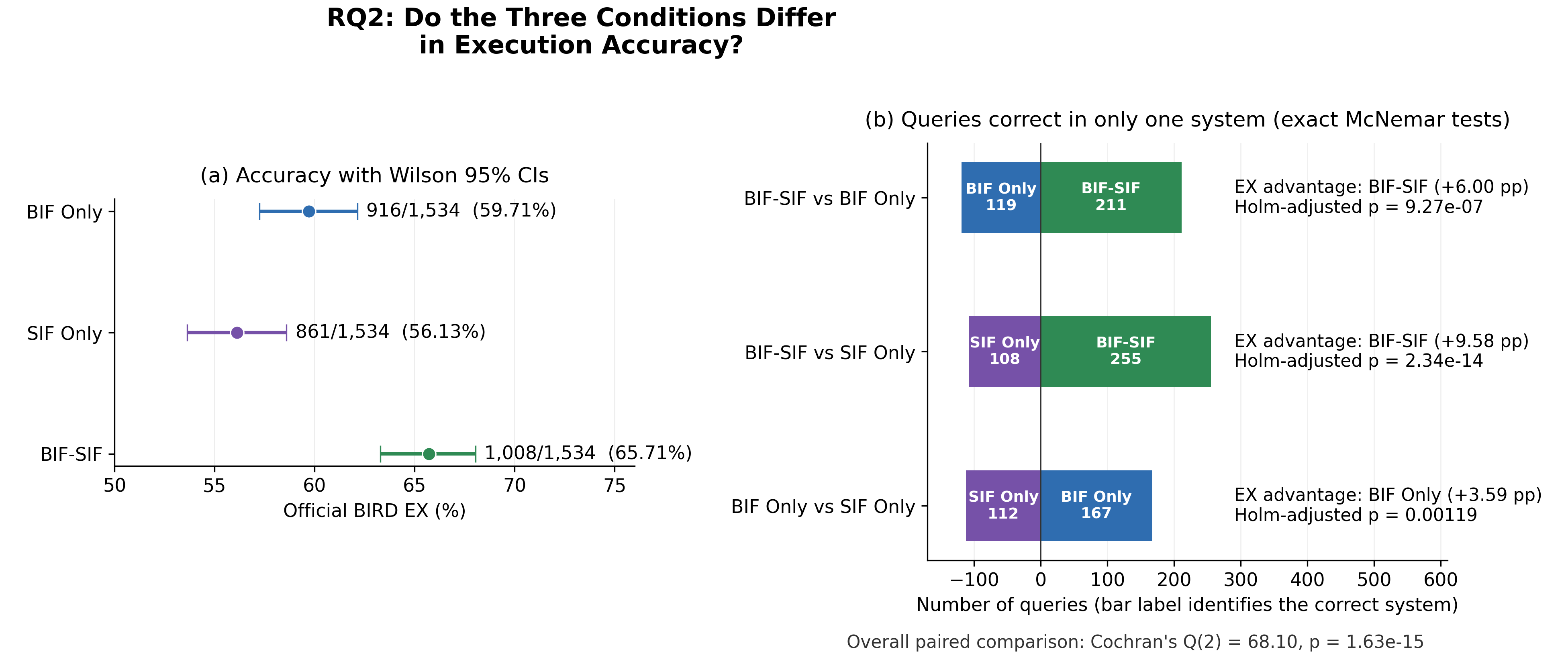}
\caption{RQ2: BIRD EX and paired comparison results for the three systems.}
\label{fig:rq2}
\end{figure*}

Figure~\ref{fig:rq2} reports the complete benchmark-level correctness results together with the paired comparison directions. BIF-only answered 916 of 1,534 queries correctly for 59.71\% Official BIRD EX; SIF-only answered 861 correctly for 56.13\%; and BIF-SIF answered 1,008 correctly for 65.71\%. The Wilson 95\% confidence intervals were 57.24--62.14\%, 53.63--58.59\%, and 63.30--68.04\%, respectively.

Cochran's $Q$ test showed an overall difference among the matched outcomes, $Q(2)=68.10$, $p=1.63\times10^{-15}$. Comparing BIF-SIF with BIF-only, 211 queries were correct only under BIF-SIF and 119 only under BIF-only. Comparing BIF-SIF with SIF-only, the corresponding counts were 255 and 108. BIF-only and SIF-only also disagreed on 279 queries: 167 were correct only under BIF-only and 112 only under SIF-only in that pairwise comparison. All three exact McNemar comparisons remained significant after Holm correction ($9.27\times10^{-7}$, $2.34\times10^{-14}$, and $.00119$, respectively). These results establish higher aggregate EX for BIF-SIF than either single-responsibility architecture, and higher EX for BIF-only than SIF-only, in this experimental setting.

The aggregate pattern is not uniform across all query groups. In an exploratory difficulty analysis, BIF-SIF achieved 72.76\% on simple queries, 56.90\% on moderate queries, and 48.97\% on challenging queries. Relative to BIF-only, the corresponding differences were 6.05, 7.54, and only 0.69 percentage points; relative to SIF-only, they were 9.08, 10.78, and 8.97 points. Across the 11 databases, BIF-SIF achieved the highest EX on nine, but not on \texttt{california\_schools} or \texttt{superhero}, and its advantage over BIF-only on \texttt{card\_games} was only 0.52 points. No separate significance tests were conducted for these subgroups, so they are descriptive rather than claims of domain-specific superiority.

RQ2 establishes significantly higher overall EX for BIF-SIF than either single-responsibility architecture, and higher EX for BIF-only than SIF-only. The paired counts show changes in both directions, while subgroup results indicate that the advantage varies across difficulty levels and databases. RQ3 examines the query-level outcomes and associated SQL and clarification records.

\subsection{RQ3: Query-Level Success, Failure, and Regression}

\begin{figure}[t]
\centering
\includegraphics[width=0.95\columnwidth]{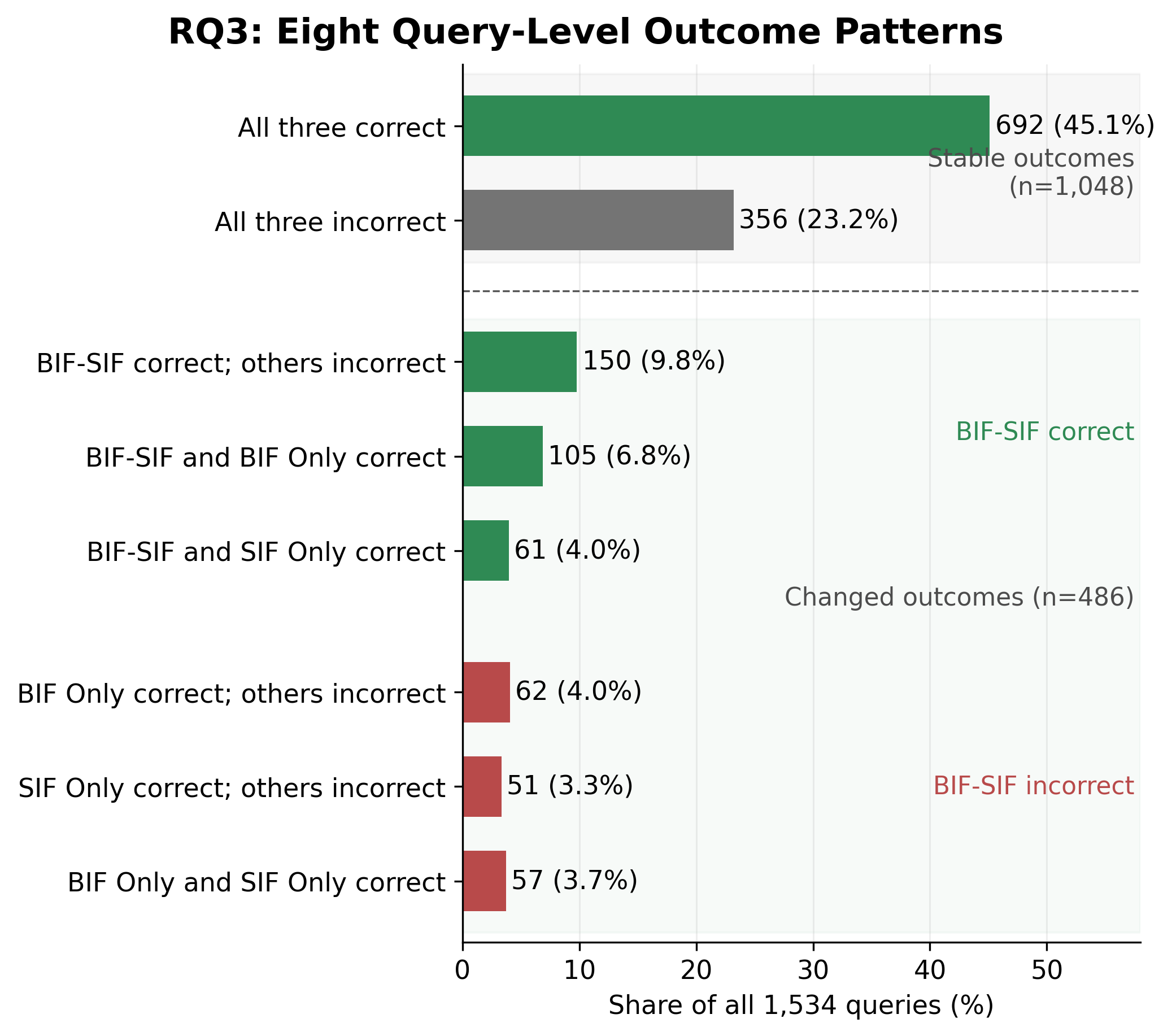}
\caption{RQ3: Query-level correctness combinations across the three systems.}
\label{fig:rq3patterns}
\end{figure}

The three architectures were all correct for 692 queries (45.11\%) and all incorrect for 356 (23.21\%). Thus, 1,048 queries (68.32\%) had the same correctness outcome under all architectures, while at least one architecture differed for 486 queries (31.68\%). Figure~\ref{fig:rq3patterns} reports all eight correctness combinations and makes the direction of those differences explicit.

Among the 486 differing outcomes, BIF-only and SIF-only disagree on 279 queries: 167 are correct only under BIF-only and 112 only under SIF-only in their pairwise comparison. BIF-SIF answers 150 queries (9.78\% of the full benchmark) correctly that both single-responsibility architectures fail, while 57 (3.72\%) show the reverse pattern. Thus, the combined architecture provides additional successful coverage alongside regressions.

The other four differing patterns comprise 105 queries correct under BIF-only and BIF-SIF, 61 under SIF-only and BIF-SIF, 62 under BIF-only alone, and 51 under SIF-only alone. Together with the 150 combined-only successes and 57 reverse cases, these counts account for all 486 differing outcomes and the paired gains and losses reported in RQ2.

Within these 486 cases, BIF-SIF is correct for 316 and incorrect for 170; these are subsets of its 1,008 total successes and 526 total failures. Five timeout-affected cases are excluded only from SQL-structure comparison, leaving 481 comparable queries. Initial--final SQL comparison and clarification--SQL linkage retain all 486 cases (Table~\ref{tab:rq3-scope}).

\begin{table*}[t]
\centering
\small
\caption{Query counts used in the RQ3 analyses}
\label{tab:rq3-scope}
\setlength{\tabcolsep}{4pt}
\begin{tabular}{lrrr}
\toprule
Analysis & BIF-SIF correct & BIF-SIF incorrect & Total \\
\midrule
SQL-structure comparison (5 timeouts excluded) & 313 & 168 & 481 \\
Initial--final SQL comparison (no exclusions) & 316 & 170 & 486 \\
Clarification--SQL linkage (no exclusions) & 316 & 170 & 486 \\
\bottomrule
\end{tabular}
\end{table*}

For BIF-SIF-correct cases, the structural analysis records where it matches the gold SQL while an incorrect single-responsibility output differs; for BIF-SIF-incorrect cases, the direction is reversed. Multiple SQL-component differences may be recorded per query.

All 170 BIF-SIF regressions relative to at least one correct single-responsibility architecture were reviewed. Two timeouts were excluded from SQL-content comparison. For the remaining 168 cases, gold SQL, correct single-responsibility SQL, BIF-SIF clarification records, intermediate representations, and final SQL were compared. Each case received one \emph{primary observed failure mechanism}, representing its most prominent recorded divergence.

\begin{table*}[t]
\centering
\small
\caption{Observed failure mechanisms in BIF-SIF errors ($N=168$)}
\label{tab:rq3-failures}
\begin{tabular}{lrr}
\toprule
Observed failure mechanism & Queries & Proportion \\
\midrule
Output representation distortion & 38 & 22.62\% \\
Over-projection & 37 & 22.02\% \\
Predicate or scope distortion & 32 & 19.05\% \\
Source or join distortion & 27 & 16.07\% \\
Compound over-engineering & 14 & 8.33\% \\
Aggregation or calculation distortion & 7 & 4.17\% \\
Temporal scope distortion & 6 & 3.57\% \\
Grouping or multiplicity distortion & 6 & 3.57\% \\
Ordering or tie distortion & 1 & 0.60\% \\
\midrule
Total & 168 & 100.00\% \\
\bottomrule
\end{tabular}
\end{table*}

Table~\ref{tab:rq3-failures} reports all nine primary mechanisms. The four most frequent are output representation distortion (38 queries; 22.62\%), over-projection (37; 22.02\%), predicate or scope distortion (32; 19.05\%), and source or join distortion (27; 16.07\%), together accounting for 79.76\% of executable regressions. Compound over-engineering accounts for 14 cases (8.33\%).

Output representation distortion concerns the returned identifier, value representation, or output form; over-projection concerns additional columns beyond those required by the gold SQL. Predicate or scope distortion changes qualifying records, while source or join distortion changes database linkage. The smaller categories cover compound changes, calculations, temporal scope, grouping or multiplicity, and ordering or ties.

\begin{figure}[t]
\centering
\includegraphics[width=0.98\columnwidth]{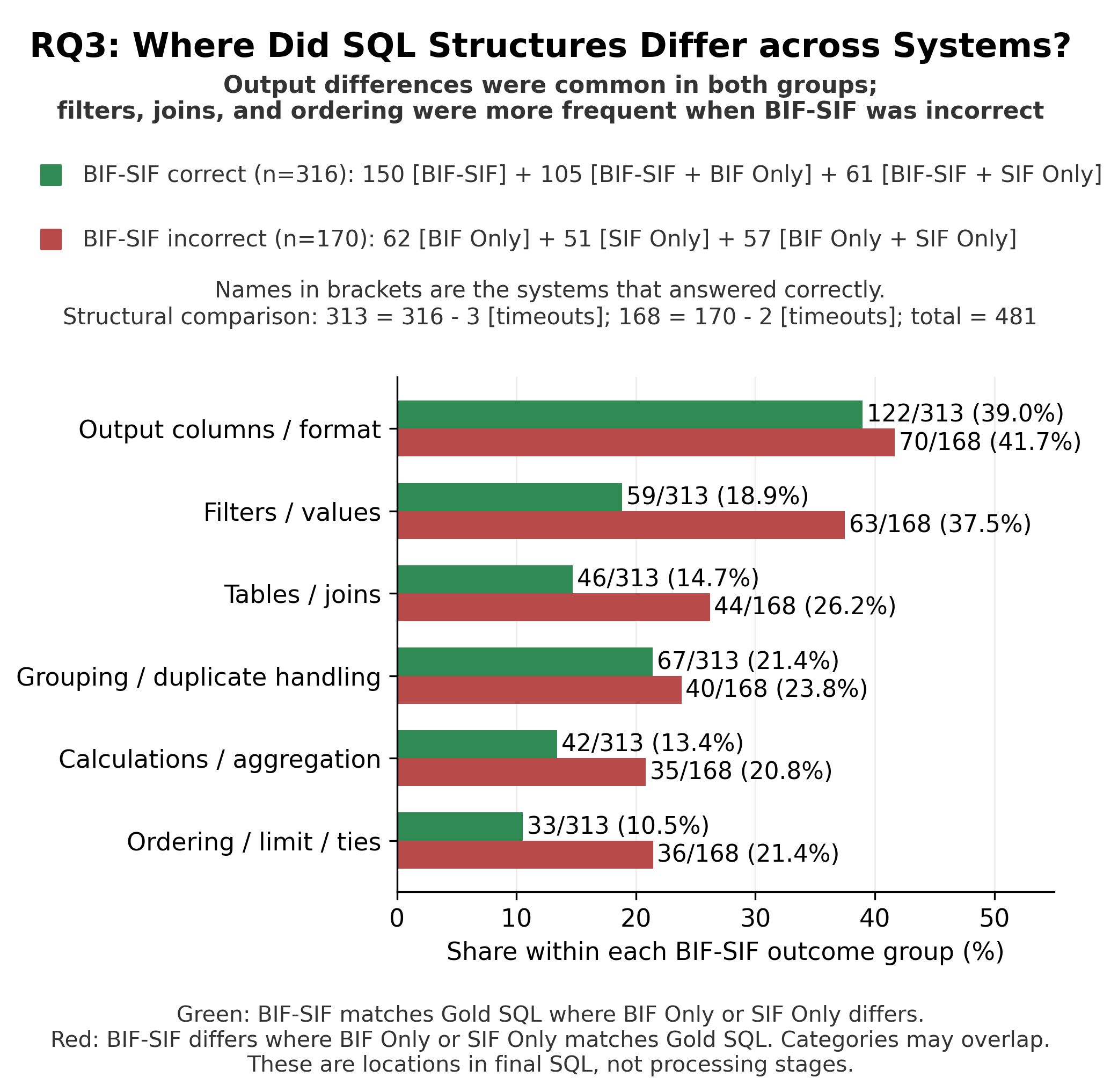}
\caption{RQ3: SQL-structure differences across 481 queries.}
\label{fig:sql-components}
\end{figure}

Figure~\ref{fig:sql-components} compares six SQL components across the 481 structurally comparable cases: output columns and format, filters and values, tables and joins, grouping and duplicate handling, calculation and aggregation, and ordering or number of returned rows. This multi-label analysis records every component with a distinguishing choice, whereas Table~\ref{tab:rq3-failures} assigns one primary mechanism per executable regression.

As Figure~\ref{fig:sql-components} shows, output columns and format are the most common observed difference in both directions: 122 of 313 BIF-SIF-correct cases (38.98\%) and 70 of 168 BIF-SIF-incorrect cases (41.67\%). Because these rates are close, output differences are a common issue in both gains and regressions rather than a feature that distinguishes one direction. The clearest asymmetry appears in filters and values (18.85\% correct versus 37.50\% incorrect), followed by tables and joins (14.70\% versus 26.19\%) and ordering or number of returned rows (10.54\% versus 21.43\%). Across all six components, BIF-SIF-incorrect cases contain more co-occurring differences on average: 1.71 categories per query compared with 1.18 in the correct group.

Across all 486 differing outcomes, 481 (98.97\%) have identical initial and final BIF-SIF SQL; only five change after preflight and optional correction. Most final differences are therefore already present at initial generation.

\begin{figure}[t]
\centering
\includegraphics[width=0.98\columnwidth]{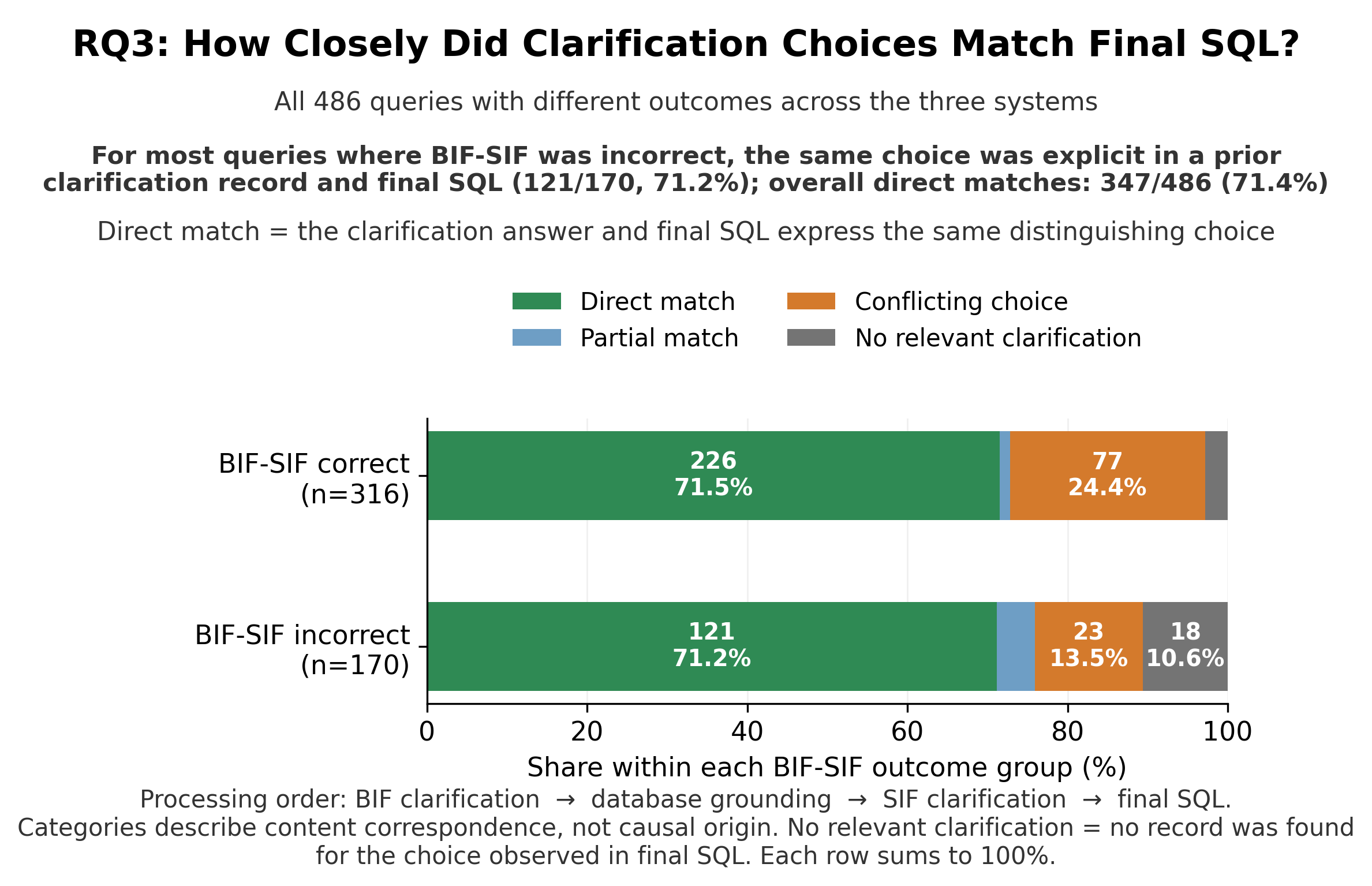}
\caption{RQ3: Clarification--SQL correspondence across 486 queries.}
\label{fig:links}
\end{figure}

Figure~\ref{fig:links} compares clarification records with final BIF-SIF SQL for all 486 differing outcomes, classifying each case as direct linkage, partial linkage, conflict, or no related clarification. Direct linkage means that a clarification response and final SQL express the same distinguishing choice.

Direct linkage occurs in 226 of 316 BIF-SIF-correct cases (71.52\%) and 121 of 170 incorrect cases (71.18\%). Partial linkage occurs in 4 versus 8 cases, conflict in 77 versus 23, and no related clarification in 9 versus 18. Across both groups, direct linkage accounts for 347 cases (71.40\%), partial linkage and conflict for 112 (23.05\%), and no related clarification for 27 (5.56\%). Conflict is more frequent in the correct group (24.37\% versus 13.53\%), while no related clarification is more frequent in the incorrect group (10.59\% versus 2.85\%).

The similar direct-linkage rates show that a clarified choice appearing in SQL does not guarantee correctness. Query 194 illustrates this: gold SQL and correct SIF-only SQL calculate age by subtracting birth year from the current year, whereas BIF-SIF confirms and implements completed birthdays. The latter is a plausible calendar interpretation but differs from the benchmark-defined calculation and is scored incorrect.

Table~\ref{tab:rq3-boundary} reports exploratory differences by gold SQL structure. For 0, 1, and 2 or more joins, BIF-SIF minus BIF-only EX is 2.54, 6.68, and 9.09 percentage points. The proportion with at least one single-responsibility architecture incorrect and BIF-SIF correct is 16.75\%, 21.38\%, and 23.97\%; the reverse pattern reaches 14.05\% for two or more joins. Greater join counts therefore accompany both additional successes and regressions.

\begin{table*}[t]
\centering
\small
\caption{Outcome changes by BIRD gold SQL structure and DB size}
\label{tab:rq3-boundary}
\begin{tabular}{p{0.20\textwidth}p{0.71\textwidth}}
\toprule
Analysis criterion & Observed result \\
\midrule
Joins 0/1/2+ & BIF-SIF minus BIF-only EX: 2.54/6.68/9.09 percentage points; proportion with at least one of BIF-only or SIF-only incorrect and BIF-SIF correct: 16.75/21.38/23.97\%; proportion with at least one of BIF-only or SIF-only correct and BIF-SIF incorrect: 10.66/10.47/14.05\% \\
Tables used 1/2/3+ & Proportion with at least one of BIF-only or SIF-only incorrect and BIF-SIF correct: 17.08/21.29/23.24\%; proportion with at least one of BIF-only or SIF-only correct and BIF-SIF incorrect: 11.02/10.32/14.11\% \\
Database size & No consistent Spearman correlation was observed between the number of tables or columns in the 11 databases and the BIF-SIF EX difference ($p>.18$) \\
\bottomrule
\end{tabular}
\end{table*}

The same table reports variation by the number of tables used in a query, but no consistent correlation between database table or column counts and the BIF-SIF EX difference across the 11 databases.

RQ3 identifies complementary coverage and regressions behind the aggregate results, with output representation, scope, and database linkage prominent among observed differences. It also shows that the appropriateness of confirmed decisions matters alongside their appearance in final SQL.

\section{Analysis and Discussion}

\subsection{Clarification Behaviour and Correctness}

RQ1 shows that BIF-only and SIF-only predominantly clarify different decisions. BIF-only concentrates on interpreting business terms or targets and selecting the intended result; SIF-only concentrates on table relationships, joins, identifiers, and output forms. Calculation-related questions appear at both levels because deciding what a metric means and deciding how to realise it using stored records are related but different tasks. This characterises the practical roles of business-intent clarification before grounding and SQL-realisation clarification during grounding.

RQ2 establishes that the implemented BIF-SIF architecture achieves significantly higher overall EX than either single-responsibility architecture. Its net advantage is 92 correct queries over BIF-only and 147 over SIF-only. The paired outcomes and exploratory subgroups also show that this advantage is not uniform across queries. Together, RQ1 and RQ2 describe what the approaches clarify and how their final correctness differs.

\subsection{Complementary Coverage and Confirmed Decisions}

RQ3 explains the composition of these aggregate outcomes. Different success subsets under BIF-only and SIF-only, additional successes under BIF-SIF, and reverse cases show both complementary coverage and limitations of the combined architecture. Its most frequent observed regression mechanisms involve output representation, additional projection, predicate scope, and database linkage. The combination therefore improves overall correctness while still altering some previously correct outcomes.

Clarification--SQL correspondence adds a further qualification: a distinguishing choice can be present in both a clarification response and final SQL in either a correct or an incorrect case. Successful transfer alone is insufficient unless the confirmed choice is appropriate for the request and benchmark-defined target. Output differences are especially relevant because BIRD EX preserves column order and requires matching result tuples. Some alternative representations may remain acceptable to users, which calls for evaluation beyond binary execution agreement.

\subsection{Positioning and Future Work}

Prior interactive Text-to-SQL research establishes clarification as a means of resolving uncertainty \cite{yao2019model,li2020piia,sphinteract2025,ding2025ambisql}. This study adds a direct comparison of business-intent and SQL-realisation clarification individually and in combination, covering question patterns, matched correctness, and query-level strengths and limitations. Its operational distinction is related to, but not identical to, intent-level and implementation-level uncertainty in BIRD-INTERACT \cite{bird_interact2026}.

The observed coverage differences and regressions motivate future experiments on selective clarification routing and consistency checks across the request, confirmed BIF/SIF decisions, and final SQL. Their effectiveness remains to be tested. Real-user studies, repeated runs, additional models and datasets, and semantic-equivalence evaluation would further assess the usefulness and stability of the findings.

\section{Limitations and Ethics}
\label{sec:limitations}

\subsection{Limitations and Threats to Validity}

The simulated user approximates benchmark-defined intent using gold SQL rather than actual human behaviour. Oracle-derived responses enter the confirmed representations, and SIF-only also retains oracle-derived analysis and technical rationale. The architectures differ in their clarification procedures, prompts, representations, and information-transfer mechanisms; the SIF in BIF-SIF is not identical to SIF-only. The findings therefore compare complete architectures under oracle-assisted interaction, without isolating the causal effect of either clarification responsibility.

BIRD EX can reject alternative outputs that satisfy part of the information need but differ in representation or projection. An internal deterministic relaxed evaluation allowed limited representational differences; the ranking of BIF-only and SIF-only changed, while BIF-SIF remained highest. That sensitivity analysis does not establish semantic or business equivalence and does not replace the primary EX results.

Clarification categories and primary failure mechanisms involve analytical judgement. Questions are classified by the main decision varying across their options, excluding selected answers, gold SQL, generated SQL, and correctness. Failure mechanisms describe observed divergences rather than independently established causal root causes. Linkage records correspondence for a distinguishing choice, not correctness of every generated SQL decision. Subgroup analyses are exploratory, and the preserved runs use one model and dataset, limiting generalisation without repeated and broader evaluation.

\subsection{Ethical Considerations}

This project uses the publicly available BIRD-SQL development dataset for academic research on Text-to-SQL clarification. No human participants were recruited, no personal data were collected or processed, and no additional data were obtained from individuals. The experimental evaluation uses a simulated user that refers to the BIRD gold SQL when responding to clarification questions; therefore, no interaction with real users is involved. The BIRD-SQL dataset is used in accordance with its published CC BY-SA 4.0 licence and is appropriately acknowledged and cited. The project does not involve restricted datasets, military or defence applications, dual-use activities, restrictions on dissemination, or other identified legal, social, ethical, professional, or commercial concerns. Accordingly, no significant ethical issues requiring formal ethical approval were identified.

\section{Conclusion}

This study compared business-intent clarification before database grounding and SQL-realisation clarification during grounding, applied individually and in combination through BIF-only, SIF-only, and BIF-SIF. All three architectures were evaluated on the same 1,534 BIRD development queries using GPT-5-mini and an oracle-assisted simulated user.

RQ1 showed distinguishable clarification patterns: BIF-only most frequently addressed term or target interpretation and result selection, whereas SIF-only most frequently addressed table relationships, joins, returned identifiers, and output forms. Calculation-related questions appeared at both levels.

RQ2 showed significant differences in final correctness: BIF-only achieved 59.71\% Official BIRD EX, SIF-only 56.13\%, and BIF-SIF 65.71\%. BIF-SIF achieved the highest aggregate correctness, with variation across exploratory query groups.

RQ3 identified query-level strengths and limitations across all 486 differing outcomes. BIF-only and SIF-only disagreed directly on 279 queries. BIF-SIF answered 150 queries correctly that both single-responsibility architectures failed, while 57 showed the reverse pattern. Among 168 executable regressions, 79.76\% fell into four primary observed mechanisms: output representation distortion, over-projection, predicate or scope distortion, and source or join distortion. Direct clarification--SQL linkage occurred at similar rates in correct and incorrect differing-outcome cases, showing that the presence of a clarified choice in SQL does not ensure correctness.

Together, the three analyses show that business-intent and SQL-realisation clarification have distinguishable practical roles, and that retaining both in the implemented BIF-to-SIF architecture improves aggregate correctness while introducing some query-level regressions. Selective clarification and consistency checking are motivated directions for future evaluation.

\balance

\end{document}